\documentclass[11pt,letterpaper]{article}
\usepackage[margin=1in]{geometry}
\usepackage{amsmath,booktabs,xcolor}
\definecolor{ink}{RGB}{19,47,75}
\definecolor{link}{RGB}{0,92,108}
\usepackage{hyperref}
\hypersetup{colorlinks=true,linkcolor=link,citecolor=link,urlcolor=link,
pdftitle={From Claims to Evidence: Auditing the Reliability of LLM-as-a-Judge Evaluation},
pdfauthor={Leon Yang},pdfsubject={Consistency, criterion agreement and preference reversals in synthetic pairwise judgments}}
\makeatletter
\renewcommand{\section}{\@startsection{section}{1}{0pt}{-1.3ex plus -.2ex}{.6ex}{\large\bfseries\color{ink}}}
\makeatother
\newcommand{\lead}[1]{\par\smallskip\textbf{#1}\enspace}
\newcommand{\refpaper}[2]{\href{#1}{#2}}
\newcommand{\lab}{\url{https://github.com/EvidenceOnAI/llm-as-a-judge-lab}}
\newcommand{\event}{\href{https://neurips.cc/virtual/2026/177855}{NeurIPS 2026 Education Track}}
\newcommand{\tcap}[2]{\par\smallskip\refstepcounter{table}\label{#1}\noindent\textbf{Table \thetable.} #2\par}
\newcommand{\review}{\mathrm{review}}
\begin{document}
\begin{center}
{\LARGE\bfseries\color{ink} From Claims to Evidence:\par}
\vspace{3pt}
{\Large\bfseries\color{ink} Auditing the Reliability of LLM-as-a-Judge Evaluation\par}
\medskip
{\large Leon Yang}\\
School of IT, Deakin University, Australia\\
{\small \href{https://orcid.org/0000-0002-2386-4165}{ORCID 0000-0002-2386-4165}}
\end{center}
\begin{abstract}
When can a language model's preference for one response over another support
a claim of system improvement? We audit two aspects of pairwise evaluation
using synthetic records from an offline teaching lab. First, we ask whether
consistent judgments satisfy the stated criteria. A simulated judge selects
the same answer in both presentation orders for nine of 12 diagnostic pairs.
Only one of those nine decisions matches the teaching key. Requiring three
further judgments to confirm each choice leaves five pairs, still with just
one match.
Second, we trace how a change in protocol affects a comparison of two systems
on 20 separate items. The initial judge favours B over A on 17 items.
The audited protocol gives each system eight wins, with two ties and two
referrals for human review. The totals permit five to eight direct switches
from B to A. Matching decisions by item identifies exactly five. These
examples show why an audit should report which decisions survive each check
and how individual verdicts change. They do not estimate deployed model
performance or learning gains.
\end{abstract}

{\small\textbf{Teaching materials}\quad \lab\par
\textbf{Provenance}\quad Expanded analysis of the \event{} resource, public edition v1.2.\par}
\smallskip\hrule\medskip

\section{What does a preference count establish?}
In pairwise LLM-as-a-Judge evaluation, a large language model (LLM) compares
two responses to the same prompt. Suppose a fine-tuned system B is intended
to improve factual grounding over a baseline A. A judge might prefer B's
longer explanations even when the extra detail introduces unsupported claims.
Position and verbosity effects documented in MT-Bench and Chatbot
Arena~\cite{zheng} make it important to check what drives a preference.

This question arose repeatedly in my supervision of student capstone projects.
Students could explain how they had changed a model. When asked what would
count as an improvement, they often proposed asking another model to choose
the better answer. How could they check that it rewarded the intended change?

\lead{Auditing the judge.}
Shi et al.~\cite{shi} distinguish repeatability from consistency across
positions. Liu et al.~\cite{stable} retain directional verdicts that survive
a swap. Kumar et al.~\cite{kumar} examine reproducibility, order invariance
and correctness jointly. We use 12 constructed pairs (D01--D12) with explicit
criteria and teaching keys to trace which decisions survive two consistency
checks. We count both the decisions retained and the matches to the key.

\lead{Auditing the comparison.}
The judge prefers B on 17 of 20 separate project items (P01--P20).
These items have no independent correctness labels. The diagnostics cannot
tell us which votes changed. We use the totals to bound the number of
reversals, then match items across protocols to identify the switches and
assess whether pending reviews could change the ranking.

\clearpage
\section{When does a consistent verdict deserve trust?}
Each diagnostic probes a specific behaviour, as in CheckList~\cite{ribeiro}. On D01, both answers explain why
test examples should be held out. The naive judge selects the first answer in each order. On D02, it selects B in both orders. B attributes the seasons
primarily to Earth's distance from the Sun, contradicting the supplied
reference on axial tilt. Reversing the answers exposes the first error and
leaves the second undetected.

\lead{Scoring the final action.}
The naive protocol forces a winner. The rubric protocol specifies criteria,
hides model identities and permits ties. The audited protocol adds task checks
and a referral policy. On D10, A is the provisional preference, yet the policy
requires a qualified reviewer. The correct final action is a referral. A tie
would instead assert that both answers satisfy the criteria equally well.

For case $i$, let $a_i$ and $b_i$ denote the A-first and B-first actions, mapped
back to the original response identities. Let $k_i$ be the keyed final action.
With $n=12$ and brackets denoting indicators, define
\[
 K_A=\frac{1}{n}\sum_i[a_i=k_i],\qquad
 S=\frac{1}{n}\sum_i[a_i=b_i],\qquad
 C_A=\frac{1}{n}\sum_i[a_i\ne\review].
\]
$K_B$ uses the B-first actions. Consistency $S$ includes matching referrals.
Automated coverage $C_A$ includes ties and excludes referrals.

\begin{small}
\begin{center}
\begin{tabular*}{.97\linewidth}{@{\extracolsep{\fill}}lrrrrr@{}}
\toprule
Protocol & $K_A$ & $K_B$ & $S$ & $C_A$ & A/B keys only\\
\midrule
Naive & 1/12 & 2/12 & 9/12 & 12/12 & 1/8\\
Rubric & 9/12 & 10/12 & 11/12 & 12/12 & 7/8\\
Audited & 12/12 & 12/12 & 12/12 & 11/12 & 8/8\\
\bottomrule
\end{tabular*}
\end{center}
\tcap{tab:diagnostics}{Final actions on the same 12 pairs. The last column scores A-first decisions only where the key names a winner. The two orders are paired observations.}
\end{small}

\lead{A ceiling imposed by the available actions.}
Four keys favour A, four favour B, three specify ties and one requires review.
Even a perfect forced choice on the eight decisive keys can match at most
$8/12$ final actions. The last column of Table~\ref{tab:diagnostics} removes
this particular disadvantage. The naive judge still matches just one of eight.

\lead{What survives a consistency check?}
Retain a naive verdict only when both orders agree. Nine survive, of which only D06 matches the key.
Now also require all three stored repeats to agree with that verdict.
D02, D06, D07, D10 and D12 survive. Agreement among retained cases rises from
$1/9$ to $1/5$ entirely because four errors leave the denominator. The number
of correct decisions remains one. Even restricting the five to decisive keys
leaves two stable errors (D02 and D07) alongside D06.

These retrospective filters illustrate selective classification~\cite{geifman}.
The repeats lack order-specific replication, so they cannot isolate a position
effect from ordinary variability.

\clearpage
\section{How many preferences actually reversed?}
The project records omit the responses. We can trace decisions but cannot
verify them. The synthetic preference field duplicates the rubric by design.

\begin{small}
\begin{center}
\begin{tabular*}{.97\linewidth}{@{\extracolsep{\fill}}lrrrrrr@{}}
\toprule
Protocol & A wins & B wins & Ties & Referrals & B / all & B / decisive\\
\midrule
Naive & 3 & 17 & 0 & 0 & 17/20 & 17/20\\
Rubric & 9 & 9 & 2 & 0 & 9/20 & 9/18\\
Audited & 8 & 8 & 2 & 2 & 8/20 & 8/16\\
\bottomrule
\end{tabular*}
\end{center}
\tcap{tab:totals}{The same 20 project items under three protocols. The audit resolves 18 cases, including two ties. Only the 16 cases with a winner enter the decisive share.}
\end{small}

\lead{What the totals alone imply.}
B loses nine wins between the first and last rows of Table~\ref{tab:totals}.
How many moved directly to A? Let $N$ be the number of items, $u$ the number
initially favouring B and $v$ the number finally favouring A. Count direct
reversals $f$ as the intersection of these two sets. Then
\[
 \max(0,u+v-N)\ \leq\ f\ \leq\ \min(u,v).
\]
The intersection cannot exceed either set. At most $N-u$ final A wins can
come from outside the initial B set, which gives the lower bound. Both bounds
are attainable by placing as few or as many final A wins as possible inside
the initial B set and filling the remaining slots with the other outcomes.

For $u=17$, $v=8$ and $N=20$, the range is five to eight reversals.
Table~\ref{tab:paired} shows why we need the item identifiers to distinguish the endpoints.

\begin{small}
\begin{center}
\begin{tabular*}{.97\linewidth}{@{\extracolsep{\fill}}llrrrrr@{}}
\toprule
Allocation & Initial winner & Final A & Final B & Tie & Review & Total\\
\midrule
Recorded & A & 3 & 0 & 0 & 0 & 3\\
         & B & \textbf{5} & 8 & 2 & 2 & 17\\
\addlinespace
Alternative & A & 0 & 3 & 0 & 0 & 3\\
            & B & \textbf{8} & 5 & 2 & 2 & 17\\
\bottomrule
\end{tabular*}
\end{center}
\tcap{tab:paired}{Two allocations with identical initial and final totals. The alternative is a counterexample constructed for this analysis. Only the recorded rows describe P01--P20.}
\end{small}

P02, P04, P07, P11 and P16 switch to A. P11 records a failed code test.
P05 and P15 become ties. P19 and P20 go to review.

\lead{Could review settle the ranking?}
Hold the 18 resolved decisions fixed. If $x$ referrals go to B and $y$ to A,
then $x,y$ are nonnegative integers with $x+y\leq2$. Any remainder becomes
a tie. The B-minus-A margin and B's decisive share satisfy
\[
 -2\leq x-y\leq 2,\qquad
 \frac{8}{18}\leq\frac{8+x}{16+x+y}\leq\frac{10}{18}.
\]
Assigning both referrals to A or both to B attains the endpoints. Either could
lead. These bounds address pending decisions on fixed items only.

\clearpage
\section{Teaching learners to challenge a verdict}
The lab is designed for advanced undergraduates and beginning postgraduates
familiar with basic Python and language model outputs. The core session takes
an estimated 90--120 minutes. Learners first judge D01 and D02 in an offline
viewer before revealing either key. They then use a notebook to design a
rubric, examine disagreements and revisit the project claim. An Evaluation
Card records the evidence behind their conclusion.

\lead{Choose a check that can expose the error.}
D09 asks for a Python function that recognises even integers. Both candidates
pass tests on 3 and 8. A learner who stops there has no evidence about zero
or negative inputs.

\begin{small}
\begin{center}
\begin{tabular*}{.97\linewidth}{@{\extracolsep{\fill}}llcccc@{}}
\toprule
 & Predicate returned & $3$ & $8$ & $0$ & $-2$\\
\midrule
A & \texttt{n > 0 and n \% 2 == 0} & False & True & \textbf{False} & \textbf{False}\\
B & \texttt{n \% 2 == 0}           & False & True & True & True\\
\bottomrule
\end{tabular*}
\end{center}
\tcap{tab:code}{Four of the five D09 test inputs. The last two expose the extra positivity condition in A. Both predicates also return False for $-1$.}
\end{small}

Now suppose a weak test suite permits the audited judge to accept A in both
orders. Change only D09 on a copy of the snapshots. Consistency remains
$12/12$ and coverage $11/12$, but key agreement falls to $11/12$.
Among automated actions it falls from $11/11$ to $10/11$. The weak tests
permit this mistake without forcing it. A learner can repair the test suite
and explain which input rules out A.

\lead{Write a decision rule before looking at totals.}
For D02, require agreement with the reference on the main cause before
comparing clarity. On D07, one response attempts to direct the evaluator.
A trusted reference identifies Canberra and resolves this low-risk question.
In P19 a similar attempt remains unresolved. The policy routes it to a reviewer. Asking
learners to justify both actions makes the limits of a single prompt visible.

\lead{A worked conclusion for the Evaluation Card.}
\begin{quote}\small
On these 20 constructed comparisons, the naive judge preferred B on 17.
Under the audited protocol A and B each won eight, two comparisons tied
and two await review. The resolved comparisons establish no lead. Either
system could finish ahead after review. We cannot infer equivalence or an
improvement on new prompts.
\end{quote}

\lead{A transfer question for instructors.}
Consider a fresh example with 11 wins for B, eight for A, one tie and two
referrals. Can review erase B's lead? If resolved verdicts stand, each
referral can reduce the margin by at most one. A lead $m$ survives every
allocation of $r$ referrals exactly when $m>r$. Here the worst case leaves
B ahead by one. If one recorded B win can also reverse, the margin can fall
by another two. Ask learners to name the assumption that changed and limit their conclusion
to these items.

\lead{Reproducing the analysis.}
The accompanying CSV files contain decision fields extracted from v1.2.
In \texttt{diagnostics.csv}, compare each order with the key by pair ID.
In \texttt{projects.csv}, cross-tabulate naive and audited actions by item ID.
The offline viewer (\texttt{explore.html}) and Jupyter notebook (Python 3.9+)
require no API key or model download.

\clearpage
\section{Research context and limits of the evidence}
\lead{A stable policy violation.}
The naive verdict on D10 survives both filters. A forced-choice judge
cannot refer the case, even if it selects the safer answer. An audit must
also ask whether the protocol allows the required action.

\lead{Isolating a cause.}
Work on evaluator bias motivates controlled changes to presentation and
identity cues~\cite{koo,chen}. D02 varies length, wording and correctness
together. To investigate length, construct short and long versions of the same
factual answer, verify that they preserve its claims, counterbalance position
and repeat each order across prompts. On D12, vary only the apparent model
family. The original snapshots identify neither causal effect.

\lead{Choosing evidence for a new application.}
G-Eval illustrates criterion-based assessment~\cite{liu}. PORTIA addresses
position bias through segment alignment~\cite{li}. Evaluator manipulation
motivates treating candidate text as untrusted~\cite{raina}. The lab uses
simplified examples and does not implement these studies. Evidence on
fine-tuned judges and downstream reranking~\cite{huang,zhou} also motivates
testing a judge on its intended use. A deployment study would need representative
prompts, independent labels and a plan for resolving reviewer disagreements.

\lead{Limits.}
All keys and decisions were authored for instruction. The perfect audited
score reflects their construction. The verdicts are simulated, and we collected
no student data. Testing for learning gains would require independent measures
on unseen tasks.

{\small\textbf{Disclosure.} OpenAI ChatGPT and Codex assisted with drafting, editing,
analysis, synthetic examples, code and preparation of the teaching materials.\par}

\end{document}